\documentclass{ifacconf}

\usepackage{graphicx}
\usepackage{amsmath}
\usepackage{amssymb}
\usepackage{booktabs}
\usepackage{natbib}  

\graphicspath{{figures/}}
\newcommand{\thOE}{\hat\theta_{\rm OE}}
\newcommand{\thPINN}{\hat\theta_{\rm PINN}}

\begin{document}

\begin{frontmatter}

\title{Physics-Informed Neural Network Identification of a Phase-Change-Material-Enhanced Heat Exchanger\thanksref{footnoteinfo}}

\thanks[footnoteinfo]{This work has been partially funded by the CNRS Energy Unit (Cellule \'Energie) through the OptiDynEC project.}

\author[First]{Shashwtee Deb Urmi} 
\author[First]{Emmanuel Witrant} 
\author[First]{Xavier Laval} 
\author[Second]{Dominic Groulx} 

\address[First]{Univ. Grenoble Alpes, CNRS, Grenoble INP, GIPSA-lab,
38000 Grenoble, France
(e-mails: Shashwtee456@gmail.com,
Emmanuel.Witrant@univ-grenoble-alpes.fr, Xavier.Laval@gipsa-lab.fr).}

\address[Second]{Laboratory of Applied Multiphase Thermal Engineering, Department of Mechanical Engineering, Dalhousie University, Halifax NS B3H 4R2, Canada
(e-mail: Dominic.Groulx@dal.ca).}

\begin{abstract}
A double-pipe heat exchanger whose annulus is filled with a phase change
material (PCM) is modelled by a hyperbolic transport equation for the
water coupled with a nonlinear effective-heat-capacity equation for the
PCM. The water-side heat-transfer coefficient is taken from a
Nusselt--Reynolds law previously identified on the same exchanger, and
four PCM-side parameters are identified from sparse measurements (inlet
and outlet water temperatures and three embedded PCM sensors): the
heat-transfer coefficient with solid and liquid PCM, the fraction of the
PCM capacity that takes part in the exchange, and the apparent width of
the melting range. Two modeling strategies are compared: an output-error criterion
on an implicit finite-difference simulator, and a physics-informed
neural network (PINN) in which the parameters are trained jointly with
the network. A structural analysis shows that the PCM sensors mainly
determine the ratio of the PCM-side coefficient to the active capacity,
and that writing the PINN physics residual in conservative form creates
a degenerate direction that biases the estimates, whereas the rate form
does not. A synthetic twin experiment with known parameters confirms
these results, and the rate-form PINN estimate agrees with the
output-error estimate along the identifiable direction. On
an independent heating--cooling experiment, the model identified by the
output-error method reduces the error on the two downstream PCM sensors
during heating from 5.7 and 5.5\,K (initial model) to 2.5 and 2.3\,K,
and the model with the PINN estimates to 3.0 and 2.7\,K, while exposing
a model deficiency during solidification.
\end{abstract}


\end{frontmatter}

\section{Introduction}
\label{sec:intro}

Latent heat storage in phase change materials (PCMs) is an attractive
way to buffer thermal energy in heating, cooling and heat-recovery
systems \citep{b1}. Integrating the PCM in a heat exchanger, for
instance in the annulus of a double-pipe exchanger, turns the device into
a compact storage unit whose dynamics are distributed, strongly
nonlinear (latent heat release around the melting temperature) and only
sparsely measured. The design of such units has been widely studied
\citep{b8,b3}, with phase change simulated by the
enthalpy--porosity method or by the effective
heat-capacity method, which spreads the latent heat over a melting
range \citep{b9}. For monitoring and control, what is needed instead is
a low-cost model calibrated on operational data, together with a
quantification of what the available sensors can reveal.

{\sloppy Control-oriented heat-exchanger models include coupled hyperbolic-parabolic
PDEs \citep{ANSARI20062401}. Assigning the wall capacity to the fluids
reduces the latter to two transport equations, which have supported
PDE observers
\citep{b23} and delay estimation \citep{b12}. In all these models the
heat-transfer coefficient $h$ is critical. It is classically obtained
from steady-state energy balances with the log mean temperature
difference (LMTD) and expressed through Nusselt--Reynolds correlations
\citep{Dittus1930,Gnielinski75,GNIELINSKI2013134}. On the
water--water version of the bench used here, \citet{Skantzikas2026}
identified a flow-dependent $h$ in this way over laminar and turbulent
regimes, with open data \citep{SkantzikasHEdata}. Such methods do not
directly apply to a PCM storage unit, whose PCM side is never at steady
state during a charge.\par}

Physics-informed neural networks (PINNs)
\citep{raissi2019} penalize the residuals of the governing equations at
collocation points, so that a network can be trained from scarce data
while remaining consistent with the physics. For heat
exchangers, \citet{majumdar2025hxpinn} used domain-decomposed PINNs to
reconstruct the internal temperature field of an industrial air
preheater from boundary measurements, using a hypernetwork trained on a
bank of PINNs to avoid retraining when the operating conditions
change. With phase change, the sharp
melting front makes PINN training difficult \citep{Madir2025}, and
PINN-based state estimation of a latent-heat storage unit required a
dedicated weighting of the data and physics losses \citep{Zhao2026}. PINN training remains
sensitive to the architecture, the activation function and the learning
rate, in particular for stiff or discontinuous heat-transfer problems,
for which \citet{Sharma2024hyper} provide systematic hyperparameter
recommendations. The balance between data and physics losses is also
delicate \citep{wang2021}. For identification, unknown physical
parameters can be trained together with the network. For a lumped
heat exchanger, \citet{Anantharaman2025} showed that the heat-transfer
coefficient is identifiable from closed-loop data, and that a standard
PINN estimate depended on the random initialization, unlike an estimator
imposing the model as a hard constraint. PINN estimates are, however,
rarely compared with a classical estimator on the same data, and the influence of the way the
physics residual is written on the parameter estimates has received
little attention.

This paper extends the GIPSA-lab heat-exchanger benchmark
\citep{b12,Skantzikas2026} by replacing the annular water with a PCM and
makes the following contributions. (i) Using the water-side
Nusselt--Reynolds law identified on the same exchanger by
\citet{Skantzikas2026}, we propose a grey-box parametrization with four
PCM-side parameters. (ii) These are identified by an output-error (OE)
criterion on an implicit finite-difference (FDM) simulator and by a
PINN with trainable parameters. A structural analysis shows which
parameter combinations the measurements determine, and that the
conservative form of the physics residual creates a degenerate
direction that biases the PINN estimates, whereas the rate form does
not; this is confirmed on experimental data and on a synthetic twin
experiment with known parameters.
(iii) The identified models are cross-validated on an independent
experiment, with a no-exchange predictor as baseline, and the PINN is also
assessed as a state reconstructor on a held-out sensor.

Section~\ref{sec:benchmark} describes the set-up and the model,
Section~\ref{sec:ident} the two identification methods,
and Section~\ref{sec:results} the identification and validation
results.

\section{Benchmark and Grey-Box Model}
\label{sec:benchmark}

\subsection{Set-up and data}

\begin{figure}
\centering
\includegraphics[width=0.88\linewidth]{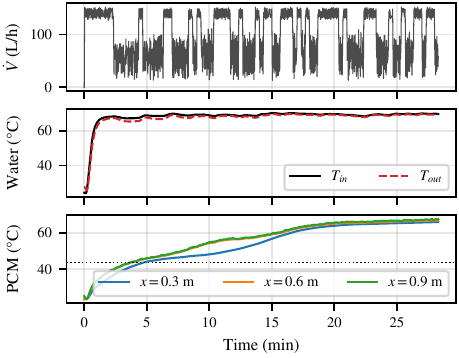}
\caption{Identification experiment: measured flow rate, inlet/outlet
water temperatures and PCM temperatures (dotted: nominal melting
temperature).}
\label{fig:data}
\end{figure}

The GIPSA-lab heat-exchanger bench, with its hot and cold water
circuits, motorized valves, flow meters and real-time acquisition, is
described in detail by \citet{Skantzikas2026}. Its core is a
double-pipe stainless-steel exchanger (Barriquand): an inner tube of
12.7\,mm inner diameter and 1.65\,mm thickness, and an outer tube of
25\,mm inner diameter and 1.5\,mm thickness over a length
$L=1.09$\,m. Here hot water (about 70\,$^\circ$C) flows in the inner
tube, and the annulus, used for the second water flow in
\citet{Skantzikas2026}, is filled with 0.28\,kg of dodecanoic acid
(melting temperature 43.5\,$^\circ$C). The inlet and outlet water
temperatures, the volumetric flow rate $\dot V$ and three PCM
temperatures at $x_s\in\{0.3,0.6,0.9\}$\,m are acquired at 10\,Hz.
Two experiments are used; their data are openly available
\citep{UrmiPCMdata}. The \emph{identification experiment}
(Fig.~\ref{fig:data}) is a 28-min charging test starting from a PCM at
24\,$^\circ$C, during which the flow valve is driven by a pseudo-random
binary sequence. The measured flow covers
15--150\,L/h (5--95\% percentiles: 26--149\,L/h). The
\emph{validation experiment} (98\,min) alternates two such PRBS heating
phases (0--29 and 59--74\,min) with cooling phases fed by the cold
loop, and ends with a short reheating. The flow of the cold loop is not
measured by the flow meter of the exchanger branch, which reads zero
during cooling; this point is addressed in Section~\ref{sec:val}.

All signals are resampled at 1\,s and the temperatures are smoothed
by a Savitzky--Golay filter (21\,s window, order 3). The first 60\,s,
during which the pump starts and the inlet temperature rises from 24 to
64\,$^\circ$C, are used only to initialize the models and are
excluded from all criteria. The outlet thermocouple offset is calibrated on a segment of the
heating--cooling (validation) experiment, 50--58\,min, where water and
PCM are at equilibrium within 0.5\,K and the inlet and outlet
temperatures should coincide: the inlet thermocouple reads
$\delta=0.15$\,K above the outlet one, and this offset is subtracted
from the expected temperature difference throughout. This segment serves only for
this sensor calibration, not to estimate any model parameter.

\subsection{Distributed model}
\label{sec:model}

Under the usual assumptions of one-dimensional plug flow, negligible
axial conduction in the water, constant water properties and an
adiabatic outer wall \citep{Skantzikas2026}, with
the inner-tube capacity split equally between the two media and the
outer-tube capacity assigned to the PCM, the water temperature
$T_w(x,t)$ and the PCM temperature $T_p(x,t)$, $x\in[0,L]$, obey
\begin{align}
E_w \frac{\partial T_w}{\partial t}
+ \rho_w c_w \dot V(t)\, \frac{\partial T_w}{\partial x}
&= -G\,\big(T_w - T_p\big),
\label{eq:water_pde}\\
E_p(T_p) \frac{\partial T_p}{\partial t}
&= \kappa k_p S_p \frac{\partial^2 T_p}{\partial x^2}
+ G\,\big(T_w - T_p\big),
\label{eq:pcm_pde}
\end{align}
with $T_w(0,t)=T_{\rm in}(t)$, zero-flux conditions for $T_p$ at
$x=0$ and $x=L$, and uniform measured initial conditions. Here
$\rho_w$ and $c_w$ are the density and specific heat of water,
$\dot V$ the volumetric flow rate, $G$ the water--PCM thermal
conductance per unit length (Section~\ref{sec:param}), $k_p$ the PCM
thermal conductivity and $\kappa\in(0,1]$ the fraction of the PCM that
takes part in the exchange (i.e. due to incomplete filling,
shrinkage on solidification, and radial gradients). All terms are
powers per unit length (W/m). The thermal capacities per unit length
(J\,K$^{-1}$m$^{-1}$) are $E_w = S_w\rho_w c_w + C_{\rm in}/2$ and
\begin{equation}
E_p(T) = \kappa\, S_p\, \rho_p\, c_{p}(T) + C_{\rm in}/2 + C_{\rm out},
\label{eq:Ep}
\end{equation}
where $S_w$ and $S_p$ are the cross-sections of the water flow and of
the PCM annulus, $\rho_p$ the PCM density, $c_p(T)$ its effective
specific heat, and $C_{\rm in}=\rho_{\rm st}c_{\rm st}S_{\rm in}$ and
$C_{\rm out}=\rho_{\rm st}c_{\rm st}S_{\rm out}$ the capacities of the
inner and outer steel tubes, of cross-sections $S_{\rm in}$ and
$S_{\rm out}$. The effective specific heat is
\begin{equation}
c_p(T) = c_{s} + B(T)\,(c_{l}-c_{s}) + L_{\rm lat}\,D(T),
\label{eq:cp_eff}
\end{equation}
where $c_s$ and $c_l$ are the specific heats of the solid and liquid
PCM, $L_{\rm lat}$ its latent heat of fusion, $B(T)$ the liquid
fraction, which rises linearly from 0 to 1 over
$[T_m-\Delta T/2,\,T_m+\Delta T/2]$, $T_m$ the melting temperature,
$\Delta T$ the width of the melting range, and $D(T)$ a Gaussian
density of mean $T_m$ and standard deviation $\Delta T/4$ which spreads
the latent heat over this range \citep{b9}. The density of dodecanoic
acid is taken equal in both phases. All constants are listed in
Table~\ref{tab:params}.

The axial conduction term of (\ref{eq:pcm_pde}) represents conduction
along $x$ through the active PCM cross-section $\kappa S_p$, hence the
factor $\kappa S_p$ that makes it a power per unit length. With the
temperature differences measured along the exchanger (a few kelvin
over 1\,m), it is of order $10^{-4}$\,W/m, against 10--250\,W/m for the
exchange term $G(T_w-T_p)$: it is negligible, and kept only for
completeness. The parameter $\kappa$ is therefore determined through
the capacity (\ref{eq:Ep}), not through the conduction term.

\begin{table}
\caption{Model constants (exchanger dimensions from \citet{Skantzikas2026}; tube diameters are inner diameters).}
\label{tab:params}
\centering
\setlength{\tabcolsep}{3pt}
\begin{tabular}{@{}lcc@{}}
\toprule
Quantity & Unit & Value\\
\midrule
Length $L$ & m & 1.09\\
Inner tube: diameter; thickness & mm & 12.7; 1.65\\
Outer tube: diameter; thickness & mm & 25; 1.5\\
Cross-sections $S_w$; $S_p$ & $10^{-4}$\,m$^2$ & 1.27; 2.90\\
Perimeters $P_w$; $P_p$ & mm & 39.9; 50.3\\
Densities $\rho_w$; $\rho_{\rm st}$; $\rho_p$ & kg\,m$^{-3}$ & 1000; 8000; 885\\
Specific heats $c_w$; $c_{\rm st}$ & J\,kg$^{-1}$K$^{-1}$ & 4185; 500\\
Capacities $E_w$; $C_{\rm in}$; $C_{\rm out}$ & J\,K$^{-1}$m$^{-1}$ & 679; 298; 500\\
PCM specific heats $c_s$; $c_l$ & J\,kg$^{-1}$K$^{-1}$ & 2180; 2390\\
Latent heat $L_{\rm lat}$ & J\,kg$^{-1}$ & 187\,200\\
Melting temperature $T_m$ & $^\circ$C & 43.5\\
PCM conductivity $k_p$ & W\,K$^{-1}$\,m$^{-1}$ & 0.15\\
\bottomrule
\end{tabular}
\end{table}

\subsection{Heat-transfer coefficient and parametrization}
\label{sec:param}

The conductance per unit length combines a water-side and a PCM-side
film coefficient, $h_w$ and $h_p$,
\begin{equation}
G = \Big(\frac{1}{h_w(\mathrm{Re})\,P_w}+\frac{1}{h_p(T_p)\,P_p}\Big)^{-1},
\label{eq:G}
\end{equation}
with $P_w$ and $P_p$ the inner and outer perimeters of the inner tube
(the conduction resistance of the thin steel wall is negligible). On
the same tube, \citet{Skantzikas2026} identified the water-side
coefficient from steady-state LMTD estimates \citep{Gnielinski75} over
laminar and turbulent regimes, with the two-regime law
$\mathrm{Nu}=(1-\gamma)\,0.726\,\mathrm{Re}^{0.240}\mathrm{Pr}^{0.4}+\gamma\, 0.257\,\mathrm{Re}^{0.395}\mathrm{Pr}^{0.4}$,
where $\mathrm{Nu}=h_w d/k_w$, $\mathrm{Re}$ and $\mathrm{Pr}$ are the
Nusselt, Reynolds and Prandtl numbers of the water flow in the tube of
diameter $d$, $k_w$ is the water conductivity and $\gamma$ a sigmoid
centred at $\mathrm{Re}=2300$ \citep{Skantzikas2026}. We
use this law as known: at 65\,$^\circ$C, 15--150\,L/h corresponds to
$\mathrm{Re}\approx950$--9500 and $h_w=290$--740\,W/(m$^2$K). Since
$h_w$ is fixed independently, the PCM-side coefficient becomes
identifiable.

The \emph{initial model} is the dynamic model
(\ref{eq:water_pde})--(\ref{eq:G}), simulated with the measured inputs
$T_{\rm in}(t)$ and $\dot V(t)$, with literature values for the
PCM-side parameters \citep{b9}: $h_p=100$\,W/(m$^2$K) in both phases,
$\kappa=1$ (the whole PCM takes part in the exchange) and
$\Delta T=5$\,K. The energy balance is consistent with the data set:
integrating $\rho_w c_w \dot V (T_{\rm in}-T_{\rm out}-\delta)$ over the
identification experiment gives 134\,kJ delivered by the water, while
bringing the PCM and the two tubes from 24 to 66\,$^\circ$C requires
about 116\,kJ. The initial model, however, concentrates the latent heat
in a narrow range: at 0.6\,m, it spends 8.6\,min between 41 and
46\,$^\circ$C, where it heats at 0.6\,K/min, and then 4\,min between 46
and 58\,$^\circ$C. The measured PCM temperatures also slow down during
melting (between about 5 and 15\,min in Fig.~\ref{fig:data}), but over a
wider and higher range: the three sensors spend only 2.4--3.2\,min
between 41 and 46\,$^\circ$C and about 9\,min between 46 and
58\,$^\circ$C, at 1.4\,K/min. This mismatch leaves errors of 4.6--4.9\,K
on the two downstream sensors (Table~\ref{tab:rmse}). We therefore
identify
\begin{align}
\theta &= (h_{p,s},\ h_{p,l},\ \kappa,\ \Delta T),
\label{eq:theta}
\end{align}
and express the PCM heat-transfer coefficient as
\begin{align}
h_p(T_p) &= h_{p,s} + B(T_p)\,(h_{p,l}-h_{p,s}),
\end{align}
where $h_{p,s}$ and $h_{p,l}$ are solid
and liquid PCM coefficients. $T_m$ is kept at its
literature value.

\section{Identification Methods}
\label{sec:ident}

\subsection{Output-error identification with an implicit FDM}\label{sec:OE_ident}

The domain is divided into $N_x=48$ cells ($\Delta x=2.3$\,cm), and
(\ref{eq:water_pde})--(\ref{eq:pcm_pde}) are integrated with a
backward-Euler scheme ($\Delta t=0.25$\,s), upwind differences for
advection, the measured $T_{\rm in}$ and $\dot V$ interpolated between
samples, and $E_p$ and $G$ evaluated at the previous time step, i.e.
the nonlinear terms are delayed by one step. The axial PCM conduction is
treated explicitly, which is stable since its Fourier number is below
$2\times 10^{-5}$ for all admissible $\kappa$ and temperatures. With $E_p$ and $G$ frozen, the discretized PCM equation at
node $i$ is linear in the new PCM temperature and gives it as a
function of the new water temperature,
$T_{p,i}^{n+1} = (\phi_i + G_i T_{w,i}^{n+1})/(\chi_{p,i}+G_i)$.
Substituting this expression into the discretized water equation
leaves a single unknown per node, and the water equation becomes the
recurrence $T_{w,i}^{n+1} = a_i T_{w,i-1}^{n+1} + b_i$ along $x$, with
\begin{equation}
a_i=\frac{m/\Delta x}{d_i},\quad
b_i=\frac{\chi_w T_{w,i}^{n} + G_i \phi_i/(\chi_{p,i}+G_i)}{d_i},
\label{eq:recurrence}
\end{equation}
where $m=\rho_w c_w \dot V$, $\chi_w=E_w/\Delta t$,
$\chi_{p,i}=E_p(T_{p,i}^n)/\Delta t$ (capacities divided by the time
step), $\phi_i$ gathers the explicit PCM
terms and $d_i = \chi_w + m/\Delta x + G_i \chi_{p,i}/(\chi_{p,i}+G_i)$.
Starting from $T_{w,0}^{n+1}=T_{\rm in}$, the recurrence has the
closed-form solution
$T_{w,i}^{n+1}=A_i\big(T_{\rm in}+\sum_{j\le i} b_j/A_j\big)$ with
$A_i=\prod_{j\le i}a_j$, which is evaluated with cumulative products
and sums, without iterations or matrix inversion. Since all these
operations are element-wise on arrays, several parameter vectors (for
instance the current estimate and its perturbations needed for a
finite-difference Jacobian) are simulated simultaneously in a single
pass. Compared with a higher resolution, reference solution ($N_x=192$,
$\Delta t=1/16$\,s), the chosen discretization changes the outlet and
PCM temperatures by 0.007 and 0.002\,K (RMS), far below the model
errors of Section~\ref{sec:results}.

For a parameter vector $\theta$, let $\hat T_{\rm out}(k;\theta)$ be the
water temperature at the last node ($x=L$), and
$\hat T_p(x_s,k;\theta)$ the PCM temperature at the sensor abscissa
$x_s$ (linear interpolation between nodes), both at sample time $k$,
obtained by simulating the FDM model from the measured initial state
with the measured inputs $T_{\rm in}$ and $\dot V$. The OE estimate
$\thOE$ minimizes
\begin{multline}
V(\theta)=\sum_{k}\Big[\sigma_o^{-2}\big(\hat T_{\rm out}(k;\theta)-T_{\rm out}(k)-\delta\big)^2\\
+ \sigma_p^{-2}\sum_{s=1}^{3}\big(\hat T_{p}(x_s,k;\theta)-T_{p,s}(k)\big)^2\Big],
\label{eq:oe}
\end{multline}
over the samples $k\geq 60$\,s, where $T_{\rm out}(k)$ and $T_{p,s}(k)$
are the measured outlet and PCM temperatures, and $\sigma_o=0.25$\,K and
$\sigma_p=1$\,K weight the two groups of residuals according to the
smaller range of the outlet signal.

The parameters are not optimized directly but in transformed
coordinates, $\log h_{p,s}$, $\log h_{p,l}$, $\log \Delta T$ and
$\mathrm{logit}\,\kappa=\ln\big(\kappa/(1-\kappa)\big)$, for two
reasons. First, these maps send the admissible sets ($h_p,\Delta T>0$,
$0<\kappa<1$) onto $\mathbb R$, so that an unconstrained optimizer can
be used and every iterate is physically meaningful. Second, they put
parameters of very different magnitudes (from $\kappa<1$ to
$h_p\sim10^2$) on comparable scales: a unit step in $\log h_p$ is a
relative change of $h_p$, which improves the conditioning of the
Jacobian and makes the standard deviations directly interpretable as
relative uncertainties. The criterion is minimized with a trust-region
Gauss--Newton method and finite-difference Jacobians; three different
initializations converge to the same minimum. Asymptotic standard
deviations and correlations are obtained from the Jacobian
\citep{ljung1999}. They assume white, independent residuals, whereas
ours are strongly autocorrelated, being dominated by model errors
rather than by measurement noise. The number of independent data is
then much smaller than the number of samples, and the true uncertainty
is larger than these values. 
We use them only to compare how well the
parameters are determined and to reveal their correlations.

\subsection{PINN with trainable parameters}
\label{sec:pinn}

A fully connected network $\mathcal N$ with four
hidden layers of 64 $\tanh$ units defines a map from an input vector
to two scalar outputs, $\mathcal N:\mathbb R^{15}\to\mathbb R^2$,
$z\mapsto(N_w(z),N_p(z))$. Its input is built from the normalized
coordinates $(\tilde x,\tilde t)=(x/L,t/t_f)$, where $t_f$ is the
duration of the experiment, as
$z(\tilde x,\tilde t)=\big(\tilde x,\tilde t,\{\sin(2\pi k\tilde t),\cos(2\pi k\tilde t)\}_{k\in\{1,2,4,8,16,32\}},\tilde q(t)\big)$,
with the normalized measured flow rate
$\tilde q(t)=\bar{\dot V}(t)/\langle\dot V\rangle - 1$. Here
$\bar{\dot V}$ is a 5-s moving average of the measured flow and
$\langle\dot V\rangle=97$\,L/h its mean over the experiment. $N_w$ and
$N_p$ are thus smooth scalar functions of $(x,t)$, which can be
evaluated and differentiated at any point of the domain. The flow input
lets the network represent the fast, flow-driven variations of the
water temperature, which time features alone cannot capture over a
28-min horizon during which the PRBS changes the valve opening more
than 80 times. The inlet boundary condition and the PCM initial
condition are imposed exactly by the output transformation
\begin{equation}
T_w = T_{\rm in}(t) + \tilde x\, s_w N_w,\qquad
T_p = T_{p,0} + \tilde t\, s_p N_p,
\label{eq:hard}
\end{equation}
with the scales $s_w=5$\,K and $s_p=40$\,K and the measured initial PCM
temperature $T_{p,0}$. $T_{\rm in}$ and $\bar{\dot V}$ are represented
by cubic splines, so that their time derivatives, needed in the
residuals, are consistent with the values used as inputs. The
derivatives of $T_w$ and $T_p$ with respect to $x$ and $t$ are obtained
exactly by automatic differentiation.

The physics residuals at a collocation point $(x,t)$ are
written in \emph{rate form}:
\begin{align}
r_w &= \frac{\partial T_w}{\partial t} + \frac{\rho_w c_w \dot V\,\partial_x T_w + G\,(T_w-T_p)}{E_w},\nonumber\\
r_p &= \frac{\partial T_p}{\partial t} - \frac{\kappa k_p S_p\,\partial_{xx} T_p + G\,(T_w-T_p)}{E_p(T_p)},
\label{eq:rate}
\end{align}
where $G$ is given by (\ref{eq:G}) with $h_w$ evaluated at the smoothed
measured flow. Both residuals are rates of change of a temperature
(K/s), but of very different magnitudes: the water temperature changes
on the scale of the residence time
$\tau_w=E_wL/(\rho_wc_w\langle\dot V\rangle)\approx6.6$\,s, and the PCM
temperature on the scale of the experiment, $t_f\approx28$\,min. Each
residual is therefore normalized by the characteristic rate of its own
equation,
\begin{equation}
\tilde r_w = \frac{r_w}{s_w/\tau_w},\qquad
\tilde r_p = \frac{r_p}{s_p/t_f},
\label{eq:norm}
\end{equation}
i.e.\ by about 0.8 and 0.024\,K/s. This normalization fixes the relative
weight of the two equations in the physics term: a residual is penalized
according to its size relative to the typical rate of change of the
corresponding temperature, so that neither equation dominates the
other merely because of its time scale.

At each iteration, $N_c=1024$ collocation
points $(x_i,t_i)$ are drawn uniformly in $[0,L]\times[0,t_f]$, and
$N_d=512$ sample times $t_j\geq60$\,s are drawn among the measurement
times. The loss is
\begin{equation}
\mathcal L = \frac{1}{\sigma_o^2}\,\mathcal L_{\rm out}
+ \frac{1}{\sigma_p^2}\sum_{s=1}^{3}\mathcal L_{p,s}
+ w_{\rm phys}\,\mathcal L_{\rm phys},
\label{eq:loss}
\end{equation}
with the data terms
\begin{align*}
\mathcal L_{\rm out}&=\frac{1}{N_d}\sum_{j=1}^{N_d}\big(T_w(L,t_j)-T_{\rm out}(t_j)-\delta\big)^2,\\
\mathcal L_{p,s}&=\frac{1}{N_d}\sum_{j=1}^{N_d}\big(T_p(x_s,t_j)-T_{p,s}(t_j)\big)^2,
\end{align*}
the physics term
\[
\mathcal L_{\rm phys}=\frac{1}{N_c}\sum_{i=1}^{N_c}\big(\tilde r_w(x_i,t_i)^2+\tilde r_p(x_i,t_i)^2\big),
\]
and $w_{\rm phys}\ge0$ the weight of the physics term relative to the
data terms. Within each group, the relative weights are fixed: the data
terms are weighted by $\sigma_o$ and $\sigma_p$ as in (\ref{eq:oe}),
and the two residuals by the normalization (\ref{eq:norm}). These
weights were not tuned; adaptive weighting schemes \citep{wang2021}
could be used to balance the terms automatically.

The parameters $\theta$ are trainable together with
the network weights, in the same transformed coordinates as above.
They are initialized at the literature values
($h_{p,s}=h_{p,l}=100$\,W/(m$^2$K), $\Delta T=5$\,K) and at
$\kappa=0.5$, since $\kappa=1$ lies on the boundary of the admissible
set. $\delta$ is fixed. The loss is minimized with the Adam stochastic
gradient method \citep{kingma2015adam}, with its standard moment
parameters ($\beta_1=0.9$, $\beta_2=0.999$, $\epsilon=10^{-8}$), in
three stages: 3000 iterations with $\theta$ frozen and
$w_{\rm phys}=0.01$ (data fitting); 8000 iterations with
$w_{\rm phys}=1$ and a learning rate of $3\times10^{-3}$ for the
parameters; and 4000 iterations with $w_{\rm phys}=3$ and a parameter
learning rate of $10^{-3}$. Within each stage of $n$ iterations, the
learning rate of the network weights decreases from $\eta_0$ to
$0.1\,\eta_0$ as $\eta_k=\eta_0\big(0.1+0.45\,(1+\cos(\pi k/n))\big)$,
with $\eta_0=10^{-3}$, $5\times10^{-4}$ and $2\times10^{-4}$ in the three
stages. The architecture and learning rates were chosen within the
ranges recommended for heat-transfer PINNs \citep{Sharma2024hyper} and
were not tuned further. The implementation uses a small reverse-mode
automatic-differentiation layer on NumPy, with the spatial and temporal
input derivatives propagated through the layers. Training takes about
10\,min on a single core of an Intel Xeon processor at 2.1\,GHz.

\subsection{Identifiability and choice of the residual form}
\label{sec:identifiability}

This section addresses two questions: which combinations of the
parameters $\theta$ can the measurements determine, and how does the
physics loss of the PINN act on the other combinations? Both are
answered on a simplified version of the model, which isolates the
mechanism.

Write the PCM capacity (\ref{eq:Ep}) as
$E_p=\kappa\,a(T_p)+c_0$, where $a=S_p\rho_p c_p(T_p)$ is the capacity
of the whole PCM annulus and $c_0=C_{\rm in}/2+C_{\rm out}$ that of the
tubes, and neglect the axial conduction term
(Section~\ref{sec:model}). We make two approximations:
\begin{itemize}
\item[(A1)] the capacity of the tubes is negligible, $c_0\ll\kappa a$;
\item[(A2)] the PCM-side resistance dominates in (\ref{eq:G}), so that
$G\simeq h_pP_p$.
\end{itemize}
Under (A1)--(A2), the model (\ref{eq:water_pde})--(\ref{eq:pcm_pde})
becomes
\begin{align}
E_w \partial_t T_w + \rho_w c_w \dot V\,\partial_x T_w &= -\,h_p\,P_p\,(T_w-T_p),\label{eq:simp_w}\\
\partial_t T_p &= \frac{h_p}{\kappa}\,\frac{P_p}{a(T_p)}\,(T_w-T_p).\label{eq:simp_p}
\end{align}
These approximations are idealizations. With the estimates of
Section~\ref{sec:estimates}, $c_0\simeq650$\,J/(K\,m), whereas $\kappa a$
ranges from about 370\,J/(K\,m) for solid PCM to about 3000\,J/(K\,m)
during melting; and the water side accounts for about 25\% of the total
resistance at the mean flow rate. (A1) thus holds during melting, when
most of the heat is stored, but not in the solid phase, and (A2) holds
only roughly. The results below therefore describe a mechanism rather
than exact invariances.

\begin{prop}[Identifiable combinations]
\label{prop:ident}
In the simplified model (\ref{eq:simp_w})--(\ref{eq:simp_p}), the
parameters $h_p$ and $\kappa$ enter the PCM equation (\ref{eq:simp_p})
only through the ratio $h_p/\kappa$, and the water equation
(\ref{eq:simp_w}) through $h_p$ alone. Consequently, if the water
temperature is approximated by the inlet temperature,
$T_w\simeq T_{\rm in}$, the PCM temperatures depend on $h_p$ and
$\kappa$ only through $h_p/\kappa$.
\end{prop}


The approximation $T_w\simeq T_{\rm in}$ neglects the temperature drop
of the water along the exchanger, which is small here (0.3--2.5\,K)
compared with the water--PCM temperature difference that drives the
PCM (5--40\,K). Proposition~\ref{prop:ident} then says that the PCM
sensors essentially measure the ratio $h_p/\kappa$, i.e.\ how fast the
active PCM heats up for a given temperature difference. The separate
values of $h_p$ and $\kappa$ can only be obtained from the temperature
drop itself: directly through the outlet measurement, which depends on
$h_p$ by (\ref{eq:simp_w}), and indirectly through the small correction
that the drop brings to the PCM forcing, of relative order
$(T_{\rm in}-T_{\rm out})/(T_{\rm in}-T_p)$. The departures from
(A1)--(A2) also contribute, since $c_0$ and $h_w$ enter the model
independently of the ratio. All these effects are small, so $h_p$ and
$\kappa$ are separately identifiable but only weakly: one expects a
well-determined ratio $h_p/\kappa$ and a strong correlation between
$\hat h_p$ and $\hat\kappa$, which is what Section~\ref{sec:estimates}
shows.

In the PINN, the parameters also
enter the physics loss, which is evaluated on the temperature fields
represented by the network. We call a direction of parameter space
\emph{degenerate} for a loss if moving along it decreases the loss
while the temperature fields, and hence the agreement with the data,
are unchanged: the optimizer can then follow it at no cost.

\begin{prop}[Conservative and rate residuals]\sloppy
\label{prop:cons}
In the simplified model, consider for fixed fields $(T_w,T_p)$ the
conservative residual of the PCM equation,
$r_p^{\rm c}=\kappa a\,\partial_tT_p-h_pP_p\,(T_w-T_p)$, and the rate
residual $r_p=\partial_tT_p-(h_p/\kappa)(P_p/a)(T_w-T_p)$, cf.\
(\ref{eq:rate}). Along the path
\[
(\kappa,h_p)\mapsto(\lambda\kappa,\lambda h_p),\qquad \lambda\in(0,1],
\]
which leaves $h_p/\kappa$ unchanged, $r_p^{\rm c}$ is multiplied by
$\lambda$ whereas $r_p$ is unchanged. Hence the conservative physics
loss $\|r_p^{\rm c}\|^2$ decreases as $\lambda^2$ and tends to zero as
$\lambda\to0$, for any fields: this path is a degenerate direction. The
rate physics loss $\|r_p\|^2$ is constant along the path.
\end{prop}

\begin{pf}
$r_p^{\rm c}$ is linear and homogeneous in $(\kappa,h_p)$, and $r_p$
depends on $(\kappa,h_p)$ only through $h_p/\kappa$.
\end{pf}

Propositions~\ref{prop:ident} and~\ref{prop:cons} together explain the
behaviour of the PINN. Along the direction that scales $\kappa$ and
$h_p$ together, the data carry little information
(Proposition~\ref{prop:ident}). In conservative form, the physics loss
is not neutral along this direction: it can be made arbitrarily small
by shrinking the capacity and the exchange together, whatever the
fields (Proposition~\ref{prop:cons}), so it pulls the estimates towards
$(\kappa,h_p)\to0$, and only the weak information in the outlet drop
opposes this pull. With the tube capacity included, the conservative
residual becomes $\lambda r_p^{\rm c}(1)+(1-\lambda)c_0\partial_tT_p$:
the pull remains as long as $c_0$ is small compared with the PCM
capacity, i.e.\ during melting. In rate form, the physics loss is
neutral along this direction, which is then determined by the data
alone, exactly as in the OE criterion. Section~\ref{sec:twin} checks
these predictions with known parameters.

\section{Identification and Validation Results}
\label{sec:results}

\subsection{Synthetic twin experiment}
\label{sec:twin}

To separate estimator errors from model errors, both estimators are
first applied to data generated by the FDM model with
$\theta_{\rm true}=(163,\,46.9,\,0.665,\,19.7)$, driven by the measured inputs of the
identification experiment (the OE estimate of
Section~\ref{sec:estimates}). White noise of 0.05\,K (outlet) and 0.1\,K
(PCM) is added and filtered like the real data. From three initial
points, the OE estimate converges within 0.4\% of $\theta_{\rm true}$
(its asymptotic standard deviations, $\leq0.2$\%, underestimate these
errors since the filtering correlates the residuals). The rate-form PINN, initialized and
trained as in Section~\ref{sec:pinn}, gives $(152,\,45.0,\,0.620,\,19.3)$,
i.e.\ errors of $-7$ to $-2$\% oriented along the $\kappa$--$h_p$
correlation: $h_{p,s}/\kappa$ is recovered exactly (244.5 against 244.6)
and $h_{p,l}/\kappa$ within 3\%. The conservative-form PINN first moves
along the degenerate direction of Proposition~\ref{prop:cons} ($\kappa$ drops
to 0.13 after 5000 iterations) and then slowly returns. After the same
number of iterations its errors are still 8 to 28\%, and $h_{p,l}/\kappa$
is off by 15\% (Fig.~\ref{fig:hist}, bottom). On the experimental
data, where the model is not exact, no return occurred ($\hat h_{p,s}=36$,
$\hat\kappa=0.035$ after 6500 iterations; Fig.~\ref{fig:hist}, top).

\subsection{Estimates}
\label{sec:estimates}

The estimates are gathered in Table~\ref{tab:theta}. Both methods give
an apparent melting width of about 20\,K, a fraction $\kappa$ of 66\%
to 84\% of the PCM capacity taking part in the exchange, and PCM-side
coefficients ($h_p$ and $G$) well above the initial value in the solid phase and about
two times lower in the liquid phase. This drop of the effective
coefficient at melting is the main correction of the initial model. It
suggests that, in this thin annulus, the melted layer that forms around
the tube acts mainly as an additional resistance between the water and
the sensors, rather than enhancing the exchange by natural convection.

\begin{figure}
\centering
\includegraphics[width=0.88\linewidth]{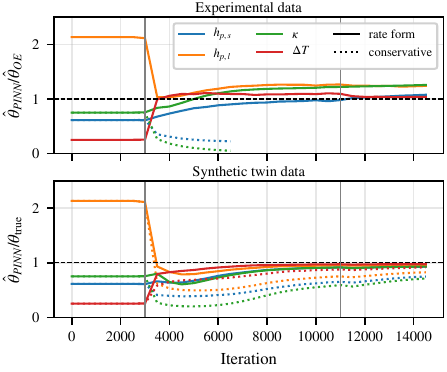}
\caption{PINN parameter histories with rate-form (solid) and
conservative-form (dotted) residuals. Top: experimental data, normalized
by $\thOE$ (conservative form: $h_{p,s}$ and $\kappa$, 6500 iterations).
Bottom: synthetic twin data, normalized by $\theta_{\rm true}$.
Vertical lines: stage changes.}
\label{fig:hist}
\end{figure}

The OE Jacobian shows strong correlations between $\hat\kappa$ and the
PCM-side coefficients (0.92 with $\hat h_{p,s}$ and 0.88 with
$\hat h_{p,l}$, calculated as described in Section~\ref{sec:OE_ident}), and the PINN and OE estimates differ precisely along
this direction. The ratio $\hat h_{p,l}/\hat\kappa$, which sets the
time constant of the active PCM in the liquid phase, is the same for
both methods (70\,W/(m$^2$K)), and $\hat h_{p,s}/\hat\kappa$ agrees
within 15\%. The PINN estimate is also stable when the sensor at
0.6\,m is removed from its training data (last column). The parameter
histories (Fig.~\ref{fig:hist}, top) show that the estimates leave the
initial values as soon as the physics loss is activated and settle
within about 5000 iterations. As in the twin experiment, the PINN and OE
estimates thus agree on the identifiable combinations, and differ along
the correlated direction.

\begin{table}
\caption{Parameters of the initial model (literature values) and
estimated parameters (OE: $\pm$ one asymptotic standard deviation).
$G_s$, $G_l$: conductances at 97\,L/h (mean flow) with solid and
liquid PCM.}
\label{tab:theta}
\centering\small
\setlength{\tabcolsep}{3.5pt}
\begin{tabular}{@{}lcccc@{}}
\toprule
 & Initial & $\thOE$ & $\thPINN$ & $\thPINN$\\
 & & & (3 sens.) & (2 sens.)\\
\midrule
$h_{p,s}$ (W\,m$^{-2}$K$^{-1}$) & 100 & 163 $\pm$ 2.0\% & 177 & 162\\
$h_{p,l}$ (W\,m$^{-2}$K$^{-1}$) & 100 & 47 $\pm$ 1.3\% & 58 & 60\\
$\kappa$ (--) & 1 & 0.66 $\pm$ 2.0\% & 0.84 & 0.82\\
$\Delta T$ (K) & 5 & 19.7 $\pm$ 1.9\% & 20.6 & 21.0\\
\midrule
$G_s$; $G_l$ (W\,m$^{-1}$K$^{-1}$) & 4.2; 4.2 & 6.2; 2.2 & 6.6; 2.6 & 6.1; 2.7\\
$h_{p,l}/\kappa$ & 100 & 70 & 70 & 74\\
\bottomrule
\end{tabular}
\end{table}

\subsection{Fit on the identification data}

\begin{figure}
\centering
\includegraphics[width=0.88\linewidth]{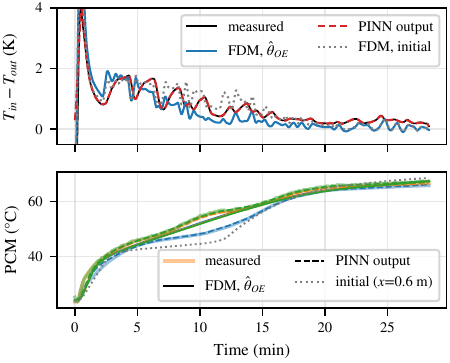}
\caption{Identification experiment. Top: temperature drop across the
exchanger (15-s moving average). Bottom: PCM temperatures (thick:
measured; solid: FDM with $\thOE$; dashed: PINN output; dotted:
initial model at 0.6\,m).}
\label{fig:fit}
\end{figure}

Table~\ref{tab:rmse} reports RMSEs for $t\geq 60$\,s. To evaluate the
outlet errors, we use as a reference the \emph{no-exchange predictor}
$\hat T_{\rm out}=T_{\rm in}$, which assumes that the water leaves the
exchanger at its inlet temperature. Since the temperature drop across
the exchanger rarely exceeds 3\,K, this predictor already has an RMSE of
only 0.94\,K, and an outlet error is meaningful only when compared with
this value. All physical models reduce it to about 0.3\,K. On the PCM
side, the initial model leaves errors of 4.58 and 4.95\,K on the two
downstream sensors (0.6 and 0.9\,m); the model with $\thOE$ reduces
them to 1.08 and 1.50\,K, and the model with $\thPINN$ to 1.53 and
1.94\,K. On the upstream sensor, all models have errors of 1.9--2.3\,K:
this sensor warms up more slowly than the two downstream ones
(Fig.~\ref{fig:data}), which a one-dimensional model cannot reproduce
and which points to a different radial position. Fig.~\ref{fig:fit}
compares the simulated signals and the PINN outputs.

The PINN \emph{output} itself fits the data much more closely
(0.02\,K at the outlet, 0.3--0.4\,K on the PCM), since its nonzero
physics residual leaves it some freedom beyond the model: this suits an
offline observer, but these are not prediction errors. A PINN trained
without the sensor at 0.6\,m reconstructs it with an RMSE of 1.26\,K,
close to the 1.08\,K of the OE model fitted on all three sensors.

\begin{table}
\caption{RMSE (K) on the identification experiment ($t\geq60$\,s).
Models: FDM driven by the measured inputs. The no-exchange predictor
concerns the outlet only. $^\ast$held-out sensor.}
\label{tab:rmse}
\centering
\setlength{\tabcolsep}{4pt}
\begin{tabular}{@{}lcc@{}}
\toprule
Model & Outlet & PCM (0.3 / 0.6 / 0.9\,m)\\
\midrule
No exchange, $\hat T_{\rm out}=T_{\rm in}$ & 0.94 & --\\
Initial model & 0.29 & 2.07 / 4.58 / 4.95\\
Model with $\thOE$ & 0.33 & 2.30 / 1.08 / 1.50\\
Model with $\thPINN$ & 0.32 & 1.92 / 1.53 / 1.94\\
PINN output (3 sensors) & 0.02 & 0.38 / 0.29 / 0.27\\
PINN output (2 sensors) & 0.01 & 0.27 / 1.26$^\ast$ / 0.31\\
\bottomrule
\end{tabular}
\end{table}

\subsection{Sensitivity to modelling assumptions}
\label{sec:sensitivity}

Identified as a free parameter, the ambient loss conductance is
0.03\,W/(m\,K): the PCM tube is well insulated and the adiabatic
assumption holds. Replacing $h_w(\mathrm{Re})$ by its value at the
mean flow rate (625\,W/(m$^2$K)) gives
$(\hat h_{p,s},\hat h_{p,l})=(157,45)$\,W/(m$^2$K) and a 1\% higher
criterion: since the PCM-side resistance dominates, the estimates are
insensitive to the water-side law.

\subsection{Cross-validation on the heating--cooling experiment}
\label{sec:val}

\begin{figure}
\centering
\includegraphics[width=0.88\linewidth]{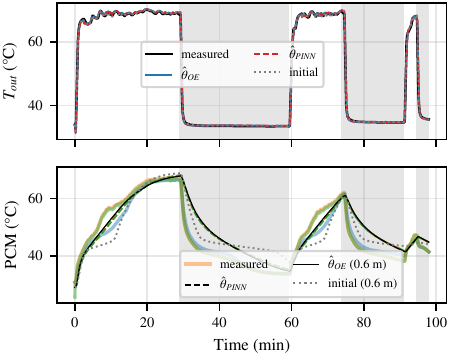}
\caption{Cross-validation (shaded: cooling with unmeasured flow). Top:
outlet. Bottom: PCM (thick: measured; dashed: $\thPINN$; solid:
$\thOE$ and dotted: initial model, at 0.6\,m).}
\label{fig:val}
\end{figure}

The identified models are simulated over the whole validation
experiment, driven by the measured inputs and without re-estimating any
parameter (Fig.~\ref{fig:val}). The PINN cannot predict this
experiment directly. Its inputs are $(x,t)$, time
features and the current flow rate, and its outputs have been fitted to
one input history, whereas the PCM temperature at a given time depends
on the whole past of $T_{\rm in}$ and $\dot V$. Using the network on
another experiment would thus require retraining it, or an
architecture that generalizes across input histories: a hypernetwork
trained on a bank of PINNs, as in \citet{majumdar2025hxpinn}, or a
neural operator that takes the input histories as inputs
\citep{lu2021deeponet}. Both require training over many input
histories, which exceeds the two experiments available. The identified parameters,
however, can be used in the FDM model. During the cooling phases the flow of the
cold loop is not measured. We fix it at 150\,L/h, the upper level of
the PRBS. Varying this value between 50 and 300\,L/h changes the PCM
RMSEs by less than 0.6\,K.

The results are summarized in Table~\ref{tab:val}. During the heating
phases, the identified models predict the PCM temperatures within
1.5--3.0\,K, against 2.2--5.7\,K for the initial model, the gain being
concentrated on the two downstream sensors. On the outlet, the error is
dominated by the two 36\,K inlet steps at 59 and 91\,min. Excluding the
three minutes following each step, all models reach 0.30--0.34\,K,
against 0.95\,K for the no-exchange predictor. During
cooling, the identified models are no better than the initial one
(5.6--6.8\,K). The measured PCM temperatures fall quickly to a
solidification plateau near 41\,$^\circ$C, whereas the model, whose
liquid-phase coefficient was identified during melting, cools too
slowly. This melting/solidification asymmetry, together with the
unmeasured cold flow, delimits the validity domain of the present
model.

\begin{table}
\caption{Cross-validation RMSE (K) on the heating--cooling experiment.
Outlet: heating phases excluding 3\,min after the inlet steps. PCM:
0.3/0.6/0.9\,m.}
\label{tab:val}
\centering
\setlength{\tabcolsep}{3pt}
\begin{tabular}{@{}lccc@{}}
\toprule
 & Outlet & PCM, heating & PCM, cooling\\
\midrule
Trivial & 0.95 & -- & --\\
Initial & 0.30 & 2.21 / 5.72 / 5.53 & 5.2 / 6.0 / 6.0\\
$\thOE$ & 0.34 & 1.80 / 2.53 / 2.29 & 5.8 / 6.8 / 6.8\\
$\thPINN$ & 0.32 & 1.50 / 2.97 / 2.74 & 5.6 / 6.7 / 6.6\\
\bottomrule
\end{tabular}
\end{table}

\section{Conclusion}
\label{sec:conclusion}

A PCM-enhanced double-pipe exchanger was identified from sparse
transient measurements. Building on the water-side Nusselt--Reynolds
law identified on the same exchanger, a four-parameter PCM-side
grey-box model was identified by an output-error method and by a PINN
with trainable parameters. With residuals written in rate form, the
PINN estimate agrees with the OE estimate along the identifiable
direction; in conservative form, it drifts along a degenerate
direction, a pitfall that should be checked whenever PINNs are used for
parameter estimation, as confirmed on synthetic twin data. The
identified model reduces the error on the downstream PCM sensors of an
independent experiment from 5.5--5.7\,K to 2.3--3.0\,K during heating,
but does not capture solidification. Future work will identify
solidification-specific parameters, add radially distributed PCM sensors
and use the model for the predictive control of the charge.

\bibliography{refs}

\end{document}